\documentclass[lettersize,journal,9pt]{IEEEtran}
\usepackage{amsmath,amsfonts}
\usepackage{algorithmic}
\usepackage{caption}
\usepackage{algorithm}
\usepackage{array}
\usepackage{orcidlink}
\usepackage[caption=false,font=normalsize,labelfont=sf,textfont=sf]{subfig}
\usepackage{textcomp}
\usepackage{stfloats}
\usepackage{url}
\usepackage{verbatim}
\usepackage{pifont}
\usepackage{graphicx}
\usepackage{booktabs}
\usepackage{bm}
\usepackage{cite}
\def\BibTeX{{\rm B\kern-.05em{\sc i\kern-.025em b}\kern-.08em
    T\kern-.1667em\lower.7ex\hbox{E}\kern-.125emX}}
\usepackage{balance}
\newcommand{\bigding}[1]{\scalebox{1.2}{\ding{#1}}}

\begin{document}
\title{IAU: Assisting the CPU for Next-Generation Multi-Million-IOPS NVMe SSDs}

\author{Yunhua Fang\orcidlink{0009-0009-4718-8825}, Rui Xie\orcidlink{0000-0003-3177-5071}, 
        Asad Ul Haq\orcidlink{0009-0003-7975-0102}, Linsen Ma\orcidlink{0009-0000-8535-7911}, 
        Kaoutar El Maghraoui\orcidlink{0000-0002-1967-8749},\\ Naigang Wang\orcidlink{0000-0001-7664-0061}, 
        Meng Wang\orcidlink{0000-0003-0928-9691},  Tong Zhang\orcidlink{0009-0009-8005-0043}

%\thanks{Received}
\thanks{Yunhua Fang, Rui Xie, Asad Ul Haq, Linsen Ma, Meng Wang, and Tong Zhang are with the Rensselaer Polytechnic Institute, Troy, NY 12180 USA.}
\thanks{Kaoutar El Maghraoui and Naigang Wang are with IBM T.J. Watson Research Center, Yorktown Heights, NY 10598 USA.}
}

% \markboth{IEEE COMPUTER ARCHITECTURE LETTERS,~Vol.~12, No.~6, February~2024}%

% 1) Wrap your license text in a \parbox or minipage, so line breaks work:
% \IEEEpubid{%
%   \makebox[\textwidth]{%    % span both columns
%     \begin{minipage}{\textwidth}
%       \centering            % or \raggedright if you prefer flush-left
%       \small
%       This work is licensed under a Creative Commons 
%       Attribution-NonCommercial-NoDerivatives 4.0 License.\\
%       For more information, see:
%       https://creativecommons.org/licenses/by-nc-nd/4.0/
%     \end{minipage}%
%   }%
% }
% \IEEEpubid{This work is licensed under a Creative Commons Attribution-NonCommercial-NoDerivatives 4.0 License. For more information, see \\ https://creativecommons.org/licenses/by-nc-nd/4.0/}

\maketitle
\thispagestyle{empty}
\pagestyle{empty}
\IEEEpubidadjcol
\begin{abstract}

Data-intensive AI workloads increasingly access data on NVMe SSDs, yet the per-I/O cost of NVMe queue processing can exhaust CPU cycles before next-generation SSDs reach their throughput limit. We propose IAU, an I/O Assistant Uncore that integrates NVMe queue execution into the CPU's cache-coherent domain. IAU retains request state on chip, generates NVMe commands and their data pointers on demand, and processes completions. A CPU core posts a compact 32-Byte descriptor per I/O, signals IAU once per batch, and reads 16-Byte completion records. We evaluate the IAU fast path on real 5th-generation Intel Xeon cores with emulated next-generation SSDs and a timing model of IAU. For 4~KB reads, IAU achieves up to 1.95$\times$ the host-side I/O processing throughput of native SPDK, with a 1.9$\times$ gain across eight cores sharing one modeled IAU. RTL synthesis in ASAP7 7~nm at 300~MHz estimates an area of 0.33~mm$^2$, including 0.727~MB of SRAM, and power of 0.18~W. The work is available at \url{https://github.com/fangyunh/IAU.git}.

\end{abstract}
%%%%%%%%%%%%%%%%%%%%%%%%%%%%%%%%%%%%%%%%%%%%%%%%%%%%%%%%%%%%%%
%%%%%%%%%%%%%%%%%%%%%%%%%%%%%%%%%%%%%%%%%%%%%%%%%%%%%%%%%%%%%%

%%%%%%%%%%%%%%%%%%%%%%%%%%%%%%%%%%%%%%%%%%%%%%%%%%%%%%%%%%%%%%
%%%%%%%%%%%%%%%%%%%%%%%%%%%%%%%%%%%%%%%%%%%%%%%%%%%%%%%%%%%%%%
\section{Introduction}

\IEEEPARstart{M}{odern} AI workloads place growing memory demands on storage because GPU memory is limited and expensive. Data such as node features for graph neural network training~\cite{GIDS} and billion-scale vector indices for retrieval-augmented generation~\cite{diskann-github} are therefore stored on NVMe SSDs to read on demand. These AI workloads issue small random reads of 512-Byte to 4~KB blocks at many millions of I/O operations per second (IOPS).
To meet this demand, the storage industry is pursuing higher NVMe throughput by aggregating multiple SSDs and increasing the IOPS of each SSD. For example, Micron demonstrated 230 million IOPS of 512-Byte random reads across 44 PCIe Gen6 SSDs using GPU-initiated requests~\cite{meredith2025micron230m}. KIOXIA's Super High IOPS SSD roadmap targets 100 million IOPS of 512-Byte random reads with PCIe Gen7, supported by an emulation-based demonstration~\cite{kioxia2026gpseries}.

As SSD and interconnect capabilities advance, a central architectural question is whether CPU-side I/O processing can scale accordingly. On the CPU side, user-space polled frameworks such as the Storage Performance Development Kit (SPDK)~\cite{Yang2017SPDKAD} and kernel-side polled paths such as io\_uring~\cite{axboe2019iouring} with SQPOLL reduce the syscall, interrupt, and scheduler overheads of earlier kernel NVMe stacks. Even a highly optimized SPDK implementation has demonstrated about ten million 4~KB IOPS on one CPU thread~\cite{walker2019spdk10m}. The overhead comes from the driver's per-I/O work. For every I/O, the driver allocates and releases a request, constructs the submission entry and its data pointers, assigns a command identifier, rings doorbells, polls the completion queue, and monitors the timeout. Because this work is paid on every I/O, it sets the IOPS ceiling of each core, forming the host CPU wall.

Consider the cycle budget at 2.1~GHz: a core sustaining 10 million IOPS has 210 cycles per I/O, while 50 and 100 million IOPS leave only 42 and 21 cycles, respectively. Assigning more CPU cores to I/O can therefore consume substantial computing resources, motivating a reduction in per-command CPU cost.

GPU-initiated storage~\cite{NVDIABaM} and DPU-based offload~\cite{DDS} move NVMe queue processing to other processors, leaving the host CPU path unchanged. 
FPGA-based NVMe host accelerators~\cite{amd_nvmeha_pb058} already offload command construction, completion processing, and doorbell management. In a discrete deployment, however, CPU communication with such an accelerator crosses PCIe. Existing CPU-integrated accelerators support functions such as data copying, checksums, compression, and queue management~\cite{KEY-INTELACC}, but do not execute the NVMe host protocol.
We propose IAU, an I/O Assistant Uncore that brings NVMe queue execution into the CPU's cache-coherent domain. IAU redesigns the host control path around coherent access to core caches: cores exchange compact descriptors and records with a shared engine and submit a batch across SSDs with one notification. IAU retains request state on chip and generates SQEs and page lists on demand. The SSD payload path remains unchanged. We implement an IAU-aware SPDK driver and evaluate it on physical Xeon cores with emulated SSDs and an IAU timing model informed by RTL synthesis. The results suggest up to 1.95$\times$ higher per-core I/O processing throughput for 4~KB reads with a small estimated silicon cost.

\begin{figure}[t]
\centering
\includegraphics[width=\columnwidth]{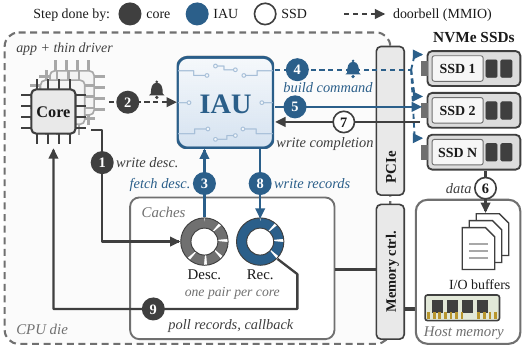}
\caption{IAU within the system architecture, placed on the CPU die beside the cores and the PCIe root complex.}
\label{fig:iau_flow}
\end{figure}

%%%%%%%%%%%%%%%%%%%%%%%%%%%%%%%%%%%%%%%%%%%%%%%%%%%%%%%%%%%%%%
%%%%%%%%%%%%%%%%%%%%%%%%%%%%%%%%%%%%%%%%%%%%%%%%%%%%%%%%%%%%%%
\section{Background}

\subsection{NVMe Queue Execution}
\label{subsec:NVMEQE}
High-performance storage frameworks such as SPDK~\cite{Yang2017SPDKAD} and io\_uring~\cite{axboe2019iouring} access SSDs through the same NVMe queue protocol. The protocol connects the host NVMe driver to an SSD through queue pairs. Each queue pair consists of a submission ring and a completion ring in host memory. The driver notifies the SSD of ring updates by writing to per-queue doorbell registers through memory-mapped I/O (MMIO). For each application read or write request, the driver builds a 64-Byte submission-queue entry (SQE) that specifies the opcode and the logical block address. The entry also carries a command identifier and the buffer location in the form of Physical Region Page (PRP) addresses or a Scatter Gather List (SGL). After placing the SQE in the submission ring, the driver writes the new ring tail to the submission queue (SQ) doorbell. The SSD then fetches the SQE by Direct Memory Access (DMA) and executes the command. The SSD reports the completion through a 16-Byte completion-queue entry (CQE) that contains the command identifier and the status. It writes this entry into the completion ring and flips the entry's phase bit to mark it as new. By repeatedly reading that bit, a polling driver detects the new CQE and then parses it. The command identifier in the CQE allows the driver to locate the original request and return its status to the application. Finally, the driver writes the new ring head to the completion queue (CQ) doorbell so that the SSD can reuse the completion slots.

The driver's cost along this path has a per-command part and a per-poll part. The per-command part covers request setup, command preparation, and command identifier assignment, followed by CQE parsing and the completion callback. The per-poll part is paid each time the driver polls a queue pair. In every poll, the driver reads the completion ring and writes the doorbells. Each doorbell write is an MMIO write that enters the CPU's posted-write queue and stalls the core when that queue is full. With delayed submission enabled, SPDK batches these writes. One doorbell write then covers all the updates that a queue pair has accumulated since its last poll. Even with batching, each doorbell serves only one queue pair, so a core that distributes the same number of in-flight commands across more queue pairs forms smaller batches and performs more doorbell writes per I/O.

% \subsection{Per-I/O Cost Characterization}

\begin{figure}[t]
\centering
\includegraphics[width=\columnwidth]{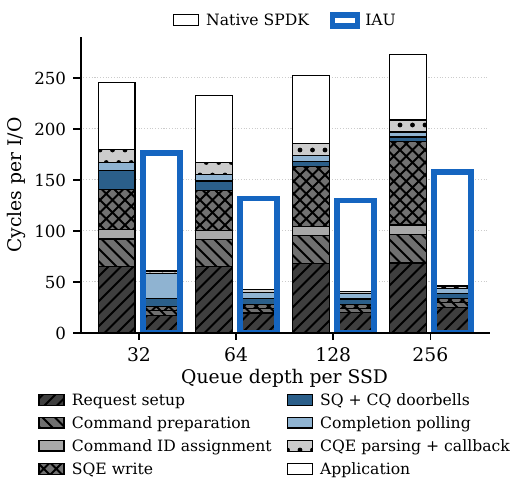}
\caption{Cycles per I/O on one core at 2.1~GHz, split by driver stage, for 4~KB random reads to four emulated SSDs as the queue depth per SSD grows from 32 to 256. The left bar of each pair is native SPDK and the framed right bar is IAU.}
\label{fig:cycle_breakdown}
\end{figure}

Figure~\ref{fig:cycle_breakdown} profiles native SPDK on one 5th-generation Intel Xeon core that issues 4~KB random reads to four emulated SSDs. Together, these SSDs provide more IOPS than the core can issue and therefore keep the core saturated. The per-command stages take most of the core's cycles per I/O, from 62\% at queue depth 32 to 73\% at queue depth 256.  Every I/O needs these stages once in its lifetime, so their cycles per I/O do not fall as the queues deepen. Deeper queues shrink only the per-poll part from 11\% to 4\% of the cycles because each poll and each doorbell write then serves more I/O.

Even eliminating the entire per-poll cost would yield only a 1.12$\times$ speedup at queue depth 32 and 1.04$\times$ at queue depth 256, holding the remaining costs fixed. This illustrates why further batching alone has limited potential in this setting and motivates moving the per-command processing itself into hardware.

%%%%%%%%%%%%%%%%%%%%%%%%%%%%%%%%%%%%%%%%%%%%%%%%%%%%%%%%%%%%%%
%%%%%%%%%%%%%%%%%%%%%%%%%%%%%%%%%%%%%%%%%%%%%%%%%%%%%%%%%%%%%%
\section{I/O Assistant Uncore}

\subsection{Architecture}
\label{sec:iau-placement}
% IAU sits on the CPU die as an on-die I/O assistant block co-located with the integrated memory controller and the PCIe root complex, shared across the cores within a chiplet. Placement of NVMe-touching logic inside the uncore has precedent, since Intel's Volume Management Device already resides there to perform PCIe enumeration and namespace registration~\cite{intel_vmd_techdoc_2023}. IAU focuses on per-IO queue execution.

% For compatibility, the POSIX, io\_uring, and SPDK application interfaces are unchanged; only the NVMe driver, or in user-space deployments the SPDK NVMe library, is aware of IAU. Its reach is therefore confined to the NVMe-protocol portion of each per-IO stage, namely the SQE encoding, PRP/SGL construction, command-identifier lifecycle, CQE parse, ring-slot management, and doorbell ordering. What stays on the host is the application portion: a compact descriptor naming each I/O by address, length, and buffer pointer, an in-flight handle holding the user callback and context, one mailbox write to wake the uncore, the callback execution, and the buffer return. Offloading the protocol portion is what frees the host of the per-IO cost floor.

IAU is an on-die I/O assistant block shared by a group of CPU cores, as shown in Figure~\ref{fig:iau_flow}. It offloads the NVMe protocol work that SPDK would otherwise perform on the core, while preserving the application-facing storage interface. The core retains I/O splitting, error-recovery policy, and application callback execution. We focus on the high-IOPS fast path of successful read and write commands.

Figure~\ref{fig:iau_flow} numbers the steps that one I/O takes. A core submits an I/O by writing a 32-Byte descriptor into its own descriptor ring (\bigding{172}). The descriptor identifies the operation, target SSD, logical block range, data buffer, and callback context. Two descriptors fill one 64-Byte cache line. The descriptor names the callback by an 8-bit index into a table that the driver registers. It carries the buffer as a virtual address, so the SSD and the application must share one I/O address space. After writing the descriptors of a batch of I/O, the core rings a single IAU doorbell (\bigding{173}) that covers all SSDs assigned to that core. As a coherent agent, IAU then fetches the cache lines that hold the new descriptors (\bigding{174}), so it usually reads these descriptor lines straight from the core's cache.

From each descriptor, IAU carries out the NVMe steps with the SSD on the core's behalf. It writes the doorbell of each SSD that has new commands (\bigding{175}) and builds each 64-Byte SQE when the SSD fetches it (\bigding{176}). While the SSD executes the command, the data moves directly between the SSD's flash and the application's buffer (\bigding{177}) without passing through IAU. The SSD then writes its CQE to IAU (\bigding{178}). The SSD's queue addresses point into an address range that the root complex routes to IAU, so a standard SSD reads its SQEs and page lists from IAU and writes its CQEs to IAU with ordinary PCIe memory requests.

After receiving the CQE, IAU returns a 16-Byte record identifying the callback context and completion status (\bigding{179}). At high I/O rates, the record writer packs four records into one 64-Byte cache line and publishes them together. The core polls the line and invokes the corresponding callbacks (\bigding{180}). The driver bounds outstanding requests by the record-ring capacity, accounting for completions when it consumes their records, so the fast path requires no separate completion doorbell to IAU.
A lap bit in each line keeps a record of an earlier pass from being read again after the ring wraps. At low I/O rates the record writer publishes a partly filled line after at most 128~ns. This letter evaluates the saturated fast path.

The compact interface reduces the nominal size of the submission and completion structures accessed by the core from 80 to 48 Bytes per I/O, even before accounting for the native driver's tracker accesses. These sizes describe the interface footprint, not measured memory traffic. In addition, separate SSD-facing doorbells remain necessary, but IAU generates them on behalf of the core. The core-facing notification cost can thus be amortized across SSDs rather than being tied to each NVMe queue pair.
% To keep the record ring from overflowing, the IAU driver maintains a counter of the I/O that the core has submitted but not yet finished. The driver refuses new I/O once the counter reaches the limit set by the ring's size. The limit leaves room for every record that IAU may still write, so IAU never overwrites a record that the core has not read and never needs to know how far the core has read. Unlike a core that runs native SPDK, the core therefore writes no completion doorbell after polling.

\begin{figure}[t]
\centering
\includegraphics[width=\columnwidth]{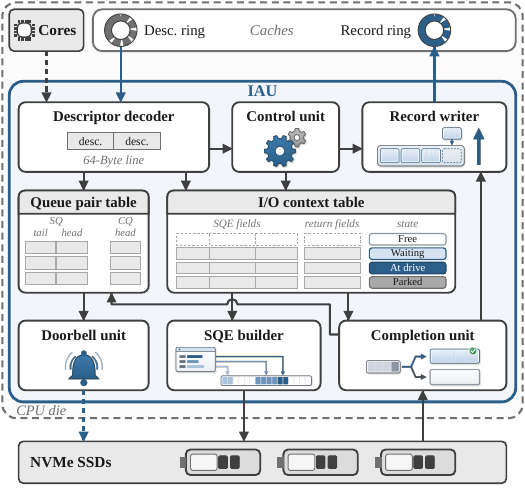}
\caption{The IAU microarchitecture. The descriptor decoder and the record writer communicate with the CPU cores. The doorbell unit, the SQE builder, and the completion unit interact with the NVMe SSDs to issue new I/O and collect completed I/O.}
\label{fig:iau_internals}
\end{figure}

\subsection{Internal Mechanisms} \label{sec:iau-mechanisms}

As shown in Figure~\ref{fig:iau_internals}, an I/O travels from the core to IAU as a descriptor and returns to the core's record ring as a record upon completion. Two tables inside IAU maintain the metadata of I/O. The queue pair table holds the head and tail pointers of each SSD's SQ and CQ. The I/O context table holds the state of every in-flight I/O. For submission, when a core rings IAU's doorbell to signal that new descriptors are ready, the descriptor decoder fetches the corresponding descriptor lines and validates all fields of each descriptor in parallel. A descriptor that fails validation is returned to the core as an exception record. For each valid descriptor, the decoder writes the I/O into a free entry of the I/O context table and changes the entry's state from `Free' to `Wait'.
The descriptor decoder also assigns the entry to the next free position of the SSD's SQ by advancing the SQ tail pointer in the queue pair table. The entry then waits in this position until the SSD fetches it.
When no entry or queue position is available, the design returns a busy record instead of blocking admission. Each core is allocated at least 256 context entries and shares the remaining entries, preventing one core from consuming another core's guaranteed allocation.

Once the entry is prepared, the doorbell unit writes the new SQ tail from the queue pair table to the SSD's SQ tail doorbell. This single write covers all commands queued since the previous write.
The SSD responds by fetching its new SQEs. 
In native SPDK, the SSD fetches each SQE from the submission ring in host memory. Before ringing the doorbell, the core must therefore allocate a tracker, assign it a command identifier, and write the 64-Byte SQE into the ring. If the data buffer spans more than two 4~KB pages, the core also writes a page list because an SQE can hold only two page addresses. 
% In native SPDK, the SSD fetches each SQE from the submission ring in host memory. Before ringing the doorbell, the core must therefore prepare everything that the SSD will read. For each I/O, the core allocates a tracker in host memory and assigns it a command identifier for locating the I/O upon completion. The core then writes the 64-Byte SQE into the ring. If the data buffer spans more than two 4~KB pages, the core also writes a page list into the tracker because an SQE can hold only two page addresses.

IAU instead builds the SQE on demand when the SSD requests it. When the SSD reads an SQ position from IAU, the SQE builder looks up the corresponding entry and retrieves its SQE fields from the I/O context table. It then constructs the 64-Byte SQE and returns it as the read response a few clock cycles later. The SQE builder uses the entry's position in the I/O context table as the command identifier, eliminating the need to assign one explicitly. For a contiguous buffer spanning more than two pages, the SQE builder provides the SSD with a page-list address. IAU handles subsequent reads to that address and computes each page-list entry from the buffer address on demand, supporting transfers of up to 128~KB. Thus, for the supported fast path, no materialized SQE, page list, or NVMe tracker is required in host memory. After the SSD fetches the SQE, the entry changes from `Wait' to `Work'.

When the SSD finishes the I/O, it writes a 16-Byte CQE to IAU. The completion unit locates the entry in the I/O context table by the command identifier that the CQE carries and updates the SQ head and the CQ head in the queue pair table to free queue positions for new I/O. The doorbell unit then writes the new CQ head to the SSD's CQ head doorbell. From the return fields of the entry and the result word of the CQE, the completion unit forms the 16-Byte record and returns the entry's state from `Work' to `Free'. The record writer gathers the records of each core into a 64-Byte cache line and then writes the line to the core's record ring.

The proposed exception path places an errored or timed-out request in a fourth state, `Parked', and notifies the core to decide how to proceed. A timed-out request must remain protected from context reuse or reissue until the original command is known to have completed or been safely terminated. Full timeout, retry, and abort recovery is beyond the scope of the evaluated fast path.

The units form a pipeline: the descriptor decoder admits one I/O while the SQE builder and completion unit process earlier requests. The I/O context table uses single-port SRAM banks with alternating read and write cycles. Absent bank conflicts and interface backpressure, a new I/O can enter each stage every two cycles, giving an ideal throughput of 150 million IOPS at 300~MHz and approximately 30 cycles of logic latency per I/O.
We synthesize the IAU RTL at 300~MHz using the ASAP7 7~nm predictive process kit~\cite{clark2016asap7}. For the design targeting eight cores, the estimated area is 0.33~mm$^2$, including 0.727~MB of SRAM, and the estimated power is 0.18~W.

%%%%%%%%%%%%%%%%%%%%%%%%%%%%%%%%%%%%%%%%%%%%%%%%%%%%%%%%%%%%%%
%%%%%%%%%%%%%%%%%%%%%%%%%%%%%%%%%%%%%%%%%%%%%%%%%%%%%%%%%%%%%%
\section{Evaluation}
\label{sec:eval}

\subsection{Methodology}
\label{sec:eval-method}
We evaluate IAU on a testbed that executes actual driver code on physical CPU cores with emulated next-generation SSDs and IAU. To isolate host-side I/O processing for future CPU and SSD architectures, we provision device service capacity beyond the core's processing capability rather than target the payload-bandwidth limits of the testbed. We use a server node equipped with a 5th-generation Intel Xeon Gold 5512U processor and fix its core frequency at 2.1~GHz. One application core runs SPDK's \texttt{spdk\_nvme\_perf} benchmark~\cite{Yang2017SPDKAD} with either the native SPDK driver or our IAU driver. 
Other cores of the same processor emulate next-generation SSDs with the timing model of NVMeVirt~\cite{nvmevirt_fast23}, configured so that each SSD completes up to 16 million I/O per second. Each application core drives four SSDs. Together, their modeled service capacity is up to 64 million IOPS per core. 
IAU runs as a software model with timing informed by RTL synthesis. A DMA engine writes both IAU's records and native SPDK's completions into memory. Both drivers charge 130~ns of core time for every doorbell write. We measured this cost for back-to-back doorbell writes to real SSDs on Intel Ice Lake servers. Native SPDK runs with delayed submission enabled. The default workload replays the 4~KB reads of the DiskANN BigANN trace~\cite{diskann-github} to four SSDs per core at a queue depth of 128. We also evaluate uniformly random 4~KB reads, writes, and a 70/30 read/write mix. We vary the per-SSD queue depth from 32 to 128 for throughput evaluation with the number of application cores from one to eight.

\subsection{Performance}
\label{sec:eval-results}

\begin{figure}[t]
\centering
\includegraphics[width=\columnwidth]{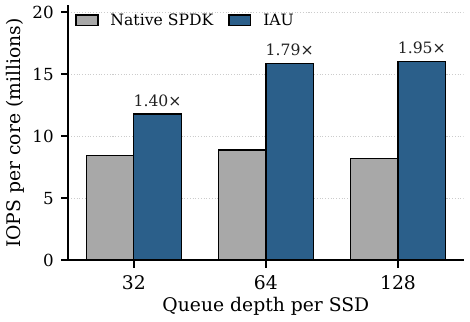}
\caption{IOPS per core of native SPDK and IAU on one core at 2.1~GHz for the 4~KB reads of the DiskANN BigANN trace to four emulated SSDs as the queue depth per SSD grows from 32 to 128.}
\label{fig:eval_depth}
\end{figure}

The stage breakdown in Figure~\ref{fig:cycle_breakdown} traces IAU's savings to the per-command work, which IAU removes almost entirely from the core. At a queue depth of 128, these stages take 83\% fewer cycles than in native SPDK. The reason is that IAU's hardware pipeline builds each SQE and processes each CQE. The core therefore only writes a 32-Byte descriptor and reads a 16-Byte record. Because these stages take about 70\% of native SPDK's cycles and the application's own code needs 35\% more cycles under IAU, the core's total cycles per I/O drop by 48\%. In terms of throughput (Figure~\ref{fig:eval_depth}), a core with IAU achieves 1.40$\times$ to 1.95$\times$ the IOPS of native SPDK at queue depths of 32 to 128. The gain is largest at a queue depth of 128 because native SPDK spends more cycles writing each SQE as the queues deepen, whereas the core with IAU writes the same 32-Byte descriptor per I/O at every depth.

\begin{figure}[t]
\centering
\subfloat[Speedup in IOPS per core]{\includegraphics[width=0.49\columnwidth]{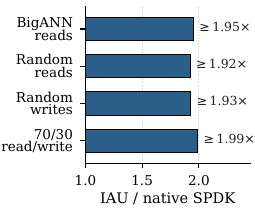}\label{fig:eval_speedup}}
\hfill
\subfloat[Scaling with cores]{\includegraphics[width=0.49\columnwidth]{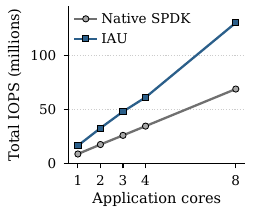}\label{fig:eval_scaling}}
\caption{Throughput of IAU and native SPDK with four SSDs per core at a queue depth of 128, shown as (a) the IOPS per core of IAU relative to native SPDK for four workloads and (b) the total IOPS of DiskANN BigANN reads with one to eight application cores.}
\label{fig:eval_perf}
\end{figure}

The speedup is largely insensitive to the access pattern, as shown in Figure~\ref{fig:eval_speedup}. Random reads, random writes, and a 70/30 read/write mix reach 1.92$\times$ to 1.99$\times$, since every read and write requires the same per-command work that IAU absorbs.
The per-core advantage also carries over to multiple cores (Figure~\ref{fig:eval_scaling}). With four SSDs per core, the eight-core configuration sharing one modeled IAU achieves 1.9$\times$ the host-side I/O processing throughput of native SPDK.

%%%%%%%%%%%%%%%%%%%%%%%%%%%%%%%%%%%%%%%%%%%%%%%%%%%%%%%%%%%%%%
%%%%%%%%%%%%%%%%%%%%%%%%%%%%%%%%%%%%%%%%%%%%%%%%%%%%%%%%%%%%%%
\section{Conclusion}

As next-generation NVMe SSDs and interconnects advance, host-side NVMe protocol execution increasingly limits the I/O rates a CPU core can sustain. IAU brings this work into a cache-coherent CPU uncore, replacing conventional software queue processing with compact requests, on-chip context tracking, and on-demand SQE generation. With physical Xeon cores and emulated SSDs, IAU improves host-side I/O processing throughput by up to 1.95$\times$ for 4~KB reads. For a fixed host-side I/O processing rate, this gain could free nearly half the CPU cores for application work. RTL synthesis suggests modest area and power, motivating IAU as a first-class CPU uncore function.
Future work will refine the compact interface and NVMe recovery mechanisms, scale IAU to future SSDs targeting 100 million IOPS, and examine arbitration and contention in a fully integrated uncore. Because IAU sees requests before the SSD transfers their data, it could help prepare IOMMU translations and manage cache placement. For example, at 16 million 4~KB IOPS, over 65~GB/s of payload data may arrive on behalf of a single core. Depending on the active buffer working set and reuse, this can stress translation caches and the memory hierarchy, motivating further architectural support beyond queue execution.
% The second question is what else limits the system and how IAU can assist. At millions of IOPS, the I/O touches more addresses and carries more data than the caches of the system can hold. The IOMMU translates the buffer address of every data transfer. In addition, 4~KB reads at the rates that IAU enables bring more than 60~GB of data per second to each core. Therefore, both the translation cache of the IOMMU and the caches of the core overflow. Every miss adds a page-table walk or a memory access. Because IAU handles every I/O before its data moves and knows which core will consume it, IAU can mitigate this problem by helping the system prepare translations and data before they are needed.
\bibliographystyle{IEEEtran}
\bibliography{reference} 

@misc{diskann-github,
   author = {Simhadri, Harsha Vardhan and Krishnaswamy, Ravishankar and Srinivasa, Gopal and Subramanya, Suhas Jayaram and Antonijevic, Andrija and Pryce, Dax and Kaczynski, David and Williams, Shane and Gollapudi, Siddarth and Sivashankar, Varun and Karia, Neel and Singh, Aditi and Jaiswal, Shikhar and Mahapatro, Neelam and Adams, Philip and Tower, Bryan and Patel, Yash},
   title = {{DiskANN: Graph-structured Indices for Scalable, Fast, Fresh and Filtered Approximate Nearest Neighbor Search}},
   url = {https://github.com/Microsoft/DiskANN},
   year = {2023}
}

@misc{meredith2025micron230m,
    author       = {Meredith, Ryan},
    title        = {{SC25} performance breakthrough: 230{M} {IOPS} in a single server},
    howpublished = {Micron Technology Blog},
    year         = {2025},
    url          = {https://www.micron.com/about/blog/storage/ssd/sc25-performance-breakthrough-230m-iops-in-a-single-server}
}

@misc{kioxia2026gpseries,
    author       = {{KIOXIA Corporation}},
    title        = {{KIOXIA} Super High {IOPS} {SSD} Accelerating the {AI} Revolution},
    howpublished = {KIOXIA Insights},
    year         = {2026},
    url          = {https://americas.kioxia.com/en-us/insights/super-high-iops-ssd-202604.html}
}

@misc{walker2019spdk10m,
  author       = {Benjamin Walker and James R. Harris},
  title        = {10.39{M} Storage {I/O} Per Second From One Thread},
  howpublished = {SPDK Official Blog},
  year         = {2019},
  month        = may,
  url          = {https://spdk.io/news/2019/05/06/nvme/},
}

@article{GIDS,
author = {Park, Jeongmin Brian and Mailthody, Vikram Sharma and Qureshi, Zaid and Hwu, Wen-mei},
title = {Accelerating Sampling and Aggregation Operations in GNN Frameworks with GPU Initiated Direct Storage Accesses},
year = {2024},
issue_date = {February 2024},
publisher = {VLDB Endowment},
volume = {17},
number = {6},
issn = {2150-8097},
pages = {1227–1240},
numpages = {14}
}

@article{DDS,
author = {Zhang, Qizhen and Bernstein, Philip A. and Chandramouli, Badrish and Hu, Jiasheng and Zheng, Yiming},
title = {DDS: DPU-Optimized Disaggregated Storage},
year = {2024},
issue_date = {July 2024},
volume = {17},
number = {11},
issn = {2150-8097},
journal = {Proc. VLDB Endow.},
pages = {3304–3317},
numpages = {14}
}

@INPROCEEDINGS {KEY-INTELACC,
author = { Yuan, Yifan and Wang, Ren and Ranganathan, Narayan and Rao, Nikhil and Kumar, Sanjay and Lantz, Philip and Sanjeepan, Vivekananthan and Cabrera, Jorge and Kwatra, Atul and Sankaran, Rajesh and Jeong, Ipoom and Kim, Nam Sung },
booktitle = { 2024 ACM/IEEE 51st Annual International Symposium on Computer Architecture (ISCA) },
title = {{ Intel Accelerators Ecosystem: An SoC-Oriented Perspective : Industry Product }},
year = {2024},
pages = {848-862},
doi = {10.1109/ISCA59077.2024.00066},
month =Jul}

@inproceedings{NVDIABaM,
    author = {Qureshi, Zaid and Mailthody, Vikram Sharma and Gelado, Isaac and Min, Seungwon and Masood, Amna and Park, Jeongmin and Xiong, Jinjun and Newburn, C. J. and Vainbrand, Dmitri and Chung, I-Hsin and Garland, Michael and Dally, William and Hwu, Wen-mei},
    title = {GPU-Initiated On-Demand High-Throughput Storage Access in the BaM System Architecture},
    year = {2023},
    booktitle = {Proceedings of the 28th ACM International Conference on Architectural Support for Programming Languages and Operating Systems},
    pages = {325–339},
}

@article{Yang2017SPDKAD,
  title={SPDK: A Development Kit to Build High Performance Storage Applications},
  author={Ziye Yang and James R. Harris and Benjamin Walker and Daniel Verkamp and Changpeng Liu and Cun-hong Chang and Gang Cao and Jonathan Stern and Vishal Verma and Luse E. Paul},
  journal={2017 IEEE International Conference on Cloud Computing Technology and Science},
  year={2017},
  pages={154-161}
}

@misc{axboe2019iouring,
  author       = {Jens Axboe},
  title        = {Efficient I/O with io\_uring},
  year         = {2019},
  howpublished = {\url{https://kernel.dk/io_uring.pdf}},
}

@manual{amd_nvmeha_pb058,
  title        = {{NVMe Host Accelerator v1.0 (PB058)}},
  author       = {{Advanced Micro Devices, Inc.}},
  year         = {2019},
  url          = {https://docs.amd.com/v/u/en-US/pb058-nvme-host-accelerator}
}

@article{clark2016asap7,
  author    = {Clark, Lawrence T. and Vashishtha, Vinay and Shifren, Lucian and Gujja, Aditya and Sinha, Saurabh and Cline, Brian and Ramamurthy, Chandar and Yeric, Greg},
  title     = {ASAP7: A 7-nm finFET predictive process design kit},
  journal   = {Microelectronics Journal},
  pages     = {105--115},
  year      = {2016},
}

@inproceedings {nvmevirt_fast23,
author = {Sang-Hoon Kim and Jaehoon Shim and Euidong Lee and Seongyeop Jeong and Ilkueon Kang and Jin-Soo Kim},
title = {{NVMeVirt}: A Versatile Software-defined Virtual {NVMe} Device},
booktitle = {21st USENIX Conference on File and Storage Technologies},
year = {2023},
pages = {379--394},
month = Feb
}

\vfill

\end{document}